\documentclass[a4paper]{article}
\usepackage[margin=2.9cm]{geometry}
\usepackage{graphicx}
\usepackage{amsmath}
\usepackage{amssymb}
\usepackage{amsthm}

\usepackage{parskip}
\usepackage{xcolor}
\usepackage{tikz}
\usepackage{appendix}
\usepackage{hyperref}
\usepackage{titlesec}
\usepackage{algorithm}
\usepackage{multicol}
\usepackage{algorithmic}
\usepackage[T1]{fontenc}
\usepackage[english]{babel}
\usepackage{wrapfig}
\usepackage{tabularx}
\usepackage{tikz}
\usepackage{booktabs}
\usetikzlibrary{arrows.meta, patterns, decorations.pathreplacing, calc}
\definecolor{cA}{HTML}{3B6FB6}
\definecolor{cB}{HTML}{E08A1E}
\definecolor{cC}{HTML}{3A9A5B}
\definecolor{cD}{HTML}{B5485D}
\definecolor{cE}{HTML}{7B5EA7}
\tikzset{
  sz/.style={draw=black!70, fill=black!15},                       %
  fs/.style={draw=black!70, pattern=north east lines, pattern color=#1}, %
  fs/.default=black!60,
  job/.style={draw=black!70, fill=#1!35},                          %
  job/.default=black,
  bat/.style={draw=black, very thick},                             %
  lbl/.style={font=\scriptsize},
  brc/.style={decorate, decoration={brace, amplitude=4pt}},
  brcm/.style={decorate, decoration={brace, amplitude=4pt, mirror}},
}

\graphicspath{{./}}

\newtheorem{theorem}{Theorem}

\newtheorem{lemma}{Lemma}[section]
\newtheorem{definition}[lemma]{Definition}

\newcommand{\Sum}{\displaystyle \sum}

\makeatletter
\newcommand*{\toccontents}{\@starttoc{toc}}
\makeatother

\hypersetup{
    colorlinks=true,
    citecolor=blue
    }

\titleformat{\section}
{\Large \bfseries \scshape}
{\thesection \space|}{0.5em}{}

\titleformat{\subsection}
{\large\scshape}
{\thesubsection \space —}{0.5em}{}[\vspace{1ex}]

\titleformat{\subsubsection}
{\scshape}
{\thesubsubsection \space —}{0.5em}{}
\title{Strong NP-hardness of serial-batch scheduling with batch availability and family setup times to minimize total completion time}

\author{
Natello Descormier
\and
Lucas Berterottière
\and
Pierre Fouilhoux
\and
Massil Hihat
\and
Safia Kedad-Sidhoum
}

\begin{document}

\maketitle

\begin{abstract}
    In this note, we provide strong-$NP$-hardness proofs for scheduling problems with serial batching, batch availability, and setup times between job families, when the objective is the sum of the completion times of the jobs. We reduce \textsc{3-Partition} to the problem in the case where machines are in any fixed numbers and in the case where the number of machines is part of the input. The complexity of this problem was still open in Potts and Kovalyov (2000)'s review on scheduling with batching problems. In the single-machine case, this problem differs from the $1 \mid \text{s-batch} \mid \sum C_i$ problem proven by Coffman et al. (1991) to be solved in polynomial time by the existence of job families and from the $1 \mid \text{s-batch}, F \mid \sum C_i$ problem proven by Cheng et al. (1994) to be solved in polynomial time by the ability to process jobs from different families in the same batch.
\end{abstract}

\tableofcontents

\newpage

\section{Introduction}

\subsection{Problem description}

Consider $n$ jobs $J_1, \dots, J_n$ partitioned into $k$ families $F_1, \dots, F_k$. Every job $J_i, i \in [n]$ has a processing time $p_i\geq 1$. For any set of jobs $X \subseteq \{J_1, \dots, J_n\}$, denote $p(X) := \sum_{J_i \in X} p_i$.

Suppose there are $m \geq 1$ identical machines to execute the jobs. Every machine $j \in [m]$ executes successive \emph{batches} named $B_{(j,1)}$ to $B_{(j,b_j)}$, which are defined as non-empty sets of jobs that partition the overall set of jobs. Batch size is unbounded. In the single-machine case, we will simply name $b$ the number of batches.

We will consider a \emph{regular} optimization criterion, meaning that there is always an optimal solution without idle times on any machine. Thus any assignment of jobs into batches $\pi : \{1, \dots, n\} \to \cup_{j = 1}^m \{(j,1), \dots, (j,b_j)\}$ is sufficient to construct a schedule.

The following assumptions and constraints need to be satisfied:
\begin{enumerate}
    \item \textbf{(Serial batching)}  We consider \emph{serial} batches, i.e. the duration of a given batch is equal to the total processing time of its jobs, plus a number of incompressible setup times defined below. 
    \item \textbf{(Batch availability)} For every job $J_i, i \in [n]$, its completion time $C_i$ is the completion time of the batch $B_{\pi(i)}$ in which it is processed. One consequence is that,  within every batch, the order in which jobs are processed is irrelevant.
    \item \textbf{(Compatible job families)} Every batch can include jobs spanning across several different families. For every batch, two kinds of setup times are to be added to its duration: a batch setup time $s_0$, and a family setup time $s$ for every family with a job within the batch.
\end{enumerate}

Given a batch $B_{(j,b)} \subseteq \{J_1, \dots, J_n\}$, we denote $\mathcal{F}_{(j,b)} := \{F_l : F_l \cap B_{(j,b)} \neq \varnothing\}$ the set of families which contain at least 1 job in $B_{(j,b)}$. The duration of the batch is defined as such:
\[\tau(B_{(j,b)}) := s_0 + s|\mathcal{F}_{(j,b)}| + p(B_{(j,b)})\]
Its end time is naturally the sum of the durations of all preceding batches, and so are the completion times of all jobs grouped into the batch:
\[\forall i, J_i \in B_{(j,b)} \implies C_i = \Sum_{b' = 1}^b \tau(B_{(j,b')})\]
For a schedule $\pi$, we will write $f(\pi) := \sum_{i = 1}^n C_i$. The problem of finding a schedule that minimizes $f$ is a scheduling problem with serial batching and setup times to minimize total completion time. It can be written in the classical $\alpha \mid \beta \mid \gamma$ notation \cite{gllk} as:
\[\alpha \in \{1, Pm, P\} \quad \beta = \text{s-batch}(s_0),s \quad \gamma = \sum_i C_i\]
In this note we will prove the following theorem, which settles the $NP$-hardness of this class of problems, thanks to reductions from \textsc{3-Partition} \cite{garey}:
\begin{theorem} The following scheduling problems with serial batching and family setup times are strongly $NP$-hard, even in the specific case where all jobs have processing times 1 or 2:
\begin{itemize}
    \item $1 \mid \text{s-batch},s \mid \sum C_i $
    \item $Pm \mid \text{s-batch},s \mid \sum C_i $ for every fixed $m \geq 2$
    \item $P \mid \text{s-batch},s \mid \sum C_i $
\end{itemize}
    \label{thm:1}
\end{theorem}

The next section will be dedicated to the single-machine case $1 \mid \text{s-batch},s \mid \sum C_i $, and the last section to the cases with multiple machines.

\subsection{Review}

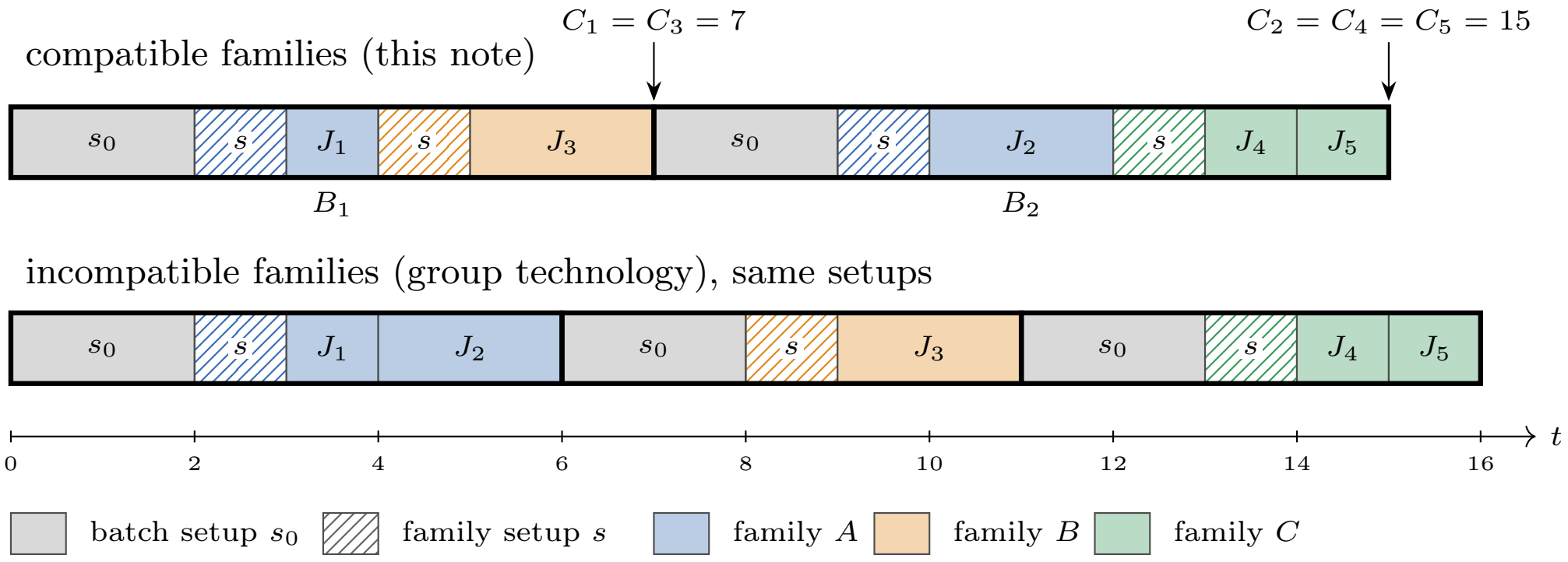
\begin{figure}[ht]
\centering
\begin{tikzpicture}[x=0.78cm, y=1cm]
  \node[anchor=south west, font=\small] at (0,2.5) {compatible families (this note)};
  \draw[sz] (0,1.75) rectangle (2,2.35) node[midway, lbl] {$s_0$};
  \draw[fs=cA] (2,1.75) rectangle (3,2.35) node[midway, lbl, fill=white, inner sep=1pt] {$s$};
  \draw[job=cA] (3,1.75) rectangle (4,2.35) node[midway, lbl] {$J_1$};
  \draw[fs=cB] (4,1.75) rectangle (5,2.35) node[midway, lbl, fill=white, inner sep=1pt] {$s$};
  \draw[job=cB] (5,1.75) rectangle (7,2.35) node[midway, lbl] {$J_3$};
  \draw[sz] (7,1.75) rectangle (9,2.35) node[midway, lbl] {$s_0$};
  \draw[fs=cA] (9,1.75) rectangle (10,2.35) node[midway, lbl, fill=white, inner sep=1pt] {$s$};
  \draw[job=cA] (10,1.75) rectangle (12,2.35) node[midway, lbl] {$J_2$};
  \draw[fs=cC] (12,1.75) rectangle (13,2.35) node[midway, lbl, fill=white, inner sep=1pt] {$s$};
  \draw[job=cC] (13,1.75) rectangle (14,2.35) node[midway, lbl] {$J_4$};
  \draw[job=cC] (14,1.75) rectangle (15,2.35) node[midway, lbl] {$J_5$};
  \draw[bat] (0,1.75) rectangle (7,2.35);
  \draw[bat] (7,1.75) rectangle (15,2.35);
  \node[lbl, below] at (3.5,1.75) {$B_1$};
  \node[lbl, below] at (11,1.75) {$B_2$};
  \draw[-{Stealth}] (7,2.9) -- (7,2.4);
  \node[lbl, above] at (7,2.85) {$C_1=C_3=7$};
  \draw[-{Stealth}] (15,2.9) -- (15,2.4);
  \node[lbl, above] at (15,2.85) {$C_2=C_4=C_5=15$};
  \node[anchor=south west, font=\small] at (0,0.65) {incompatible families (group technology), same setups};
  \draw[sz] (0,0) rectangle (2,0.6) node[midway, lbl] {$s_0$};
  \draw[fs=cA] (2,0) rectangle (3,0.6) node[midway, lbl, fill=white, inner sep=1pt] {$s$};
  \draw[job=cA] (3,0) rectangle (4,0.6) node[midway, lbl] {$J_1$};
  \draw[job=cA] (4,0) rectangle (6,0.6) node[midway, lbl] {$J_2$};
  \draw[sz] (6,0) rectangle (8,0.6) node[midway, lbl] {$s_0$};
  \draw[fs=cB] (8,0) rectangle (9,0.6) node[midway, lbl, fill=white, inner sep=1pt] {$s$};
  \draw[job=cB] (9,0) rectangle (11,0.6) node[midway, lbl] {$J_3$};
  \draw[sz] (11,0) rectangle (13,0.6) node[midway, lbl] {$s_0$};
  \draw[fs=cC] (13,0) rectangle (14,0.6) node[midway, lbl, fill=white, inner sep=1pt] {$s$};
  \draw[job=cC] (14,0) rectangle (15,0.6) node[midway, lbl] {$J_4$};
  \draw[job=cC] (15,0) rectangle (16,0.6) node[midway, lbl] {$J_5$};
  \draw[bat] (0,0) rectangle (6,0.6);
  \draw[bat] (6,0) rectangle (11,0.6);
  \draw[bat] (11,0) rectangle (16,0.6);
  \draw[->] (0,-0.45) -- (16.6,-0.45) node[right, lbl] {$t$};
  \foreach \t in {0,2,...,16} {\draw (\t,-0.5) -- (\t,-0.4); \node[font=\tiny, below] at (\t,-0.5) {\t};}
  \begin{scope}[shift={(0,-1.45)}]
    \draw[sz] (0,0) rectangle (0.6,0.35); \node[lbl, anchor=west] at (0.7,0.175) {batch setup $s_0$};
    \draw[fs=black!60] (3.4,0) rectangle (4,0.35); \node[lbl, anchor=west] at (4.1,0.175) {family setup $s$};
    \draw[job=cA] (7,0) rectangle (7.6,0.35); \node[lbl, anchor=west] at (7.7,0.175) {family $A$};
    \draw[job=cB] (9.4,0) rectangle (10,0.35); \node[lbl, anchor=west] at (10.1,0.175) {family $B$};
    \draw[job=cC] (11.8,0) rectangle (12.4,0.35); \node[lbl, anchor=west] at (12.5,0.175) {family $C$};
  \end{scope}
\end{tikzpicture}
\caption{at the top, a schedule of $1\mid\text{s-batch},s\mid\sum C_i$. At the bottom, under the incompatible-families assumption studied in~\cite{cheng},
a batch may only contain jobs from a single family.}
\label{fig:problem}
\end{figure}

$1 \mid  \text{s-batch}, s \mid \sum C_i$ differs from batch scheduling problems studied in the literature and known to be solved by polynomial algorithms, such as $1 \mid  \text{s-batch} \mid \sum C_i$ studied in \cite{coffman} and $1 \mid  \text{s-batch}, F \mid \sum C_i$ ($F$ being a fixed number of families) studied in \cite{cheng}. The former describes the case with one job family, while the latter describes a case with \emph{incompatible} job families, and its complexity depends on the number of families being fixed: see the difference in Figure \ref{fig:problem}.

According to the last review on scheduling with batching \cite{potts}, these two results were the best available on batch scheduling problems with batch availability (respectively in the single-family and the multiple-family cases). The last review on scheduling problems with setup times that includes batching problems \cite{allahverdi} considers only problems with incompatible job families.

\cite{potts} notes that the $NP$-hardness of problems with multi-operation jobs, i.e. the completion time of a job is the completion time of the last of its operations, \emph{and} batch availability is also an open question. These are not necessarily extensions of our problem though (in the sense that our problem is a particular case of those) since they are defined under the assumption that jobs from different families cannot be processed in the same batch.

The weighted-total-completion-time extension of our problem, named $- \mid  \text{s-batch}, s \mid \sum w_i C_i$, is known to be strongly $NP$-hard \cite{albers}.

\subsection{Statement on the use of artificial intelligence}

An LLM was used to derive key arguments in the following proofs. It was also used to produce Tikz code for the explanatory figures added in the note. However, making sense of the AI output and drafting the manuscript were a human process.

Our objective was a broad cartography of complexity results for scheduling problems with serial batches, job families, and job assembly. We became interested in the existence of a reduction from $1 \mid s \mid \sum C_i$, whose $NP$-hardness is still an open question, to $1 \mid \text{s-batch},s \mid \sum C_i$, which was the problem under consideration. It turned out there was a reduction from \textsc{3-Partition} giving a $NP$-hardness result for $1 \mid \text{s-batch},s \mid \sum C_i$. The proof in the multiple-machine case was again given by AI, after we asked to extend the single-machine reduction. It found this new proof without using Lemma \ref{lemma:group}. It warned that the lemma was in fact not necessary in the single-machine case, but we decided to keep it, for a clearer, more pedagogical transcription of the proof.

\newpage
\section{The single-machine case}

\subsection{A grouping lemma}

The following proof uses ideas similar to the proof of weak NP-hardness of $1 \mid  \text{s-batch}, chains \mid \sum C_i$ (reduced from \textsc{Partition}) shown in \cite{albers}, in that it uses a heavy load of "dummy" jobs of unitary processing time to force families to be grouped into one batch. This argument is grounded on the following lemma:
    \begin{lemma}
        Consider an instance of $1 \mid  \text{s-batch}, s \mid \sum C_i$. For every job family $F_l, l \in [k]$, if
        \begin{equation}
            s > (|F_l|-1) \cdot \max_{i \in F_l} p_i
            \label{eq:group}
        \end{equation}
        then in every optimal solution, all elements in $F_l$ are scheduled in the same batch.
        \label{lemma:group}
    \end{lemma}

    \begin{proof}
        We will prove the contrapositive of the lemma. Consider an optimal schedule $\pi$ into $r$ batches $(B_1, \dots, B_r)$, and suppose that there is a family $F$ whose elements are split between two batches $B_a$ and $B_b$, with $a<b$.
        
        Let $\Delta$ be the difference between the end times of batches $a$ and $b$, and $F_a = F \cap B_a$ (resp. $F_b := F \cap B_b$) be the jobs from $F$ in batch $B_a$ (resp. $B_b$) and $p(F_a)$ (resp. $p(F_b)$) the sum of the processing times of the jobs in $F_a$ (resp. $F_b$). We also denote $x := \sum_{r' = a}^{b-1} |B_{r'}|$ and $y := \sum_{r' = b}^r |B_{r'}|$.
        
        Since $\pi$ is optimal, moving the jobs in $F_a$ into $B_b$ will increase $f$. Moving the jobs in $F_b$ into $B_a$ will increase $f$ as well; hence two inequations which, combined, contradict (\ref{eq:group}).

        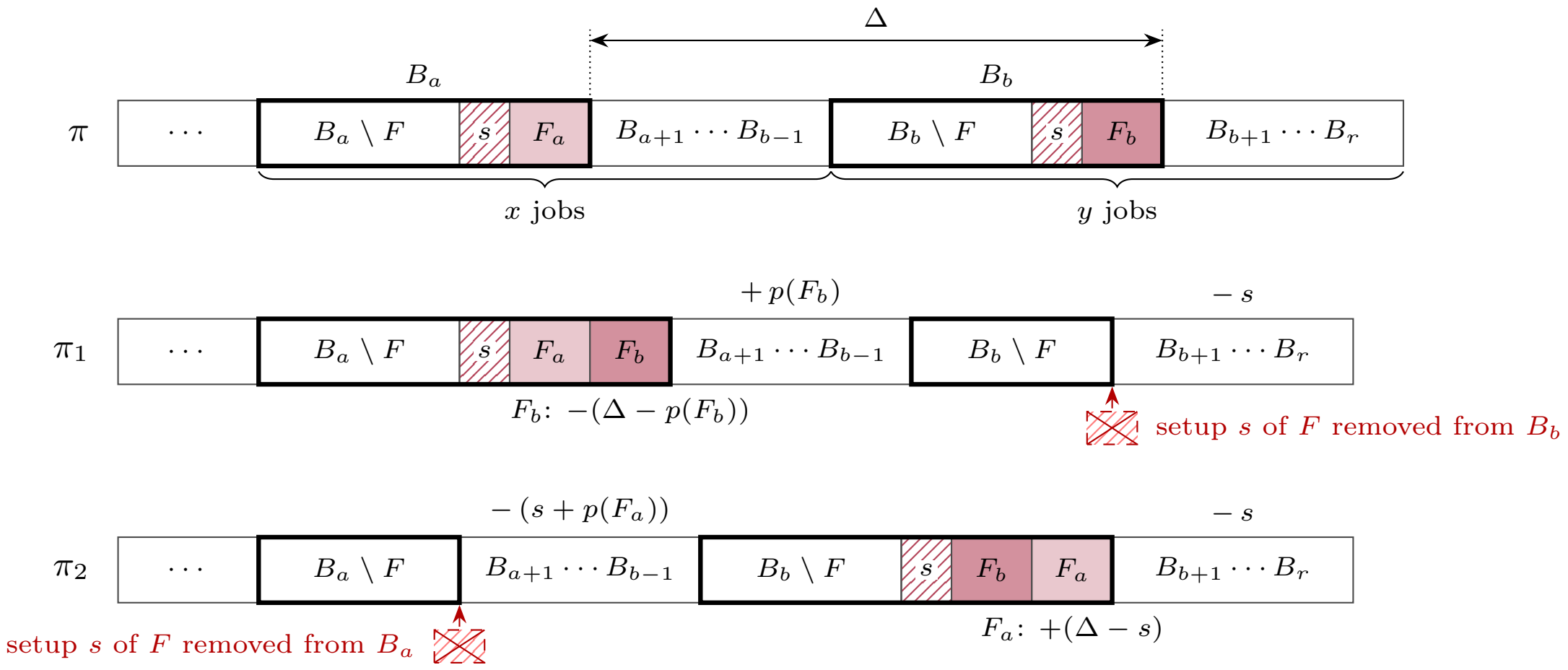
\begin{figure}[ht]
\centering
\begin{tikzpicture}[x=0.92cm, y=1cm,
    oth/.style={draw=black!70, fill=white},
    fa/.style={draw=black!70, fill=cD!30},
    fb/.style={draw=black!70, fill=cD!60},
    ghost/.style={draw=red!70!black, dashed, pattern=north east lines, pattern color=red!50},
    ann/.style={font=\scriptsize, align=center}]
  \node[anchor=east, font=\small] at (-0.15,4.3) {$\pi$};
  \draw[oth] (0,4) rectangle (1.4,4.6) node[midway, lbl] {$\cdots$};
  \draw[oth] (1.4,4) rectangle (3.4,4.6) node[midway, lbl] {$B_a\setminus F$};
  \draw[fs=cD] (3.4,4) rectangle (3.9,4.6) node[midway, lbl, fill=white, inner sep=1pt] {$s$};
  \draw[fa]  (3.9,4) rectangle (4.7,4.6) node[midway, lbl] {$F_a$};
  \draw[oth] (4.7,4) rectangle (7.1,4.6) node[midway, lbl] {$B_{a+1}\cdots B_{b-1}$};
  \draw[oth] (7.1,4) rectangle (9.1,4.6) node[midway, lbl] {$B_b\setminus F$};
  \draw[fs=cD] (9.1,4) rectangle (9.6,4.6) node[midway, lbl, fill=white, inner sep=1pt] {$s$};
  \draw[fb]  (9.6,4) rectangle (10.4,4.6) node[midway, lbl] {$F_b$};
  \draw[oth] (10.4,4) rectangle (12.8,4.6) node[midway, lbl] {$B_{b+1}\cdots B_r$};
  \draw[bat] (1.4,4) rectangle (4.7,4.6);
  \draw[bat] (7.1,4) rectangle (10.4,4.6);
  \node[lbl, above] at (3.05,4.6) {$B_a$};
  \node[lbl, above] at (8.75,4.6) {$B_b$};
  \draw[{Stealth}-{Stealth}] (4.7,5.15) -- node[above, lbl] {$\Delta$} (10.4,5.15);
  \draw[densely dotted] (4.7,4.6) -- (4.7,5.25);
  \draw[densely dotted] (10.4,4.6) -- (10.4,5.25);
  \draw[brcm] (1.4,3.95) -- node[below=4pt, lbl] {$x$ jobs} (7.1,3.95);
  \draw[brcm] (7.1,3.95) -- node[below=4pt, lbl] {$y$ jobs} (12.8,3.95);
  \node[anchor=east, font=\small] at (-0.15,2.3) {$\pi_1$};
  \draw[oth] (0,2) rectangle (1.4,2.6) node[midway, lbl] {$\cdots$};
  \draw[oth] (1.4,2) rectangle (3.4,2.6) node[midway, lbl] {$B_a\setminus F$};
  \draw[fs=cD] (3.4,2) rectangle (3.9,2.6) node[midway, lbl, fill=white, inner sep=1pt] {$s$};
  \draw[fa]  (3.9,2) rectangle (4.7,2.6) node[midway, lbl] {$F_a$};
  \draw[fb]  (4.7,2) rectangle (5.5,2.6) node[midway, lbl] {$F_b$};
  \draw[oth] (5.5,2) rectangle (7.9,2.6) node[midway, lbl] {$B_{a+1}\cdots B_{b-1}$};
  \draw[oth] (7.9,2) rectangle (9.9,2.6) node[midway, lbl] {$B_b\setminus F$};
  \draw[oth] (9.9,2) rectangle (12.3,2.6) node[midway, lbl] {$B_{b+1}\cdots B_r$};
  \draw[bat] (1.4,2) rectangle (5.5,2.6);
  \draw[bat] (7.9,2) rectangle (9.9,2.6);
  \draw[ghost] (9.65,1.45) rectangle (10.15,1.75);
  \draw[red!70!black] (9.65,1.45) -- (10.15,1.75) (9.65,1.75) -- (10.15,1.45);
  \draw[red!70!black, -{Stealth}] (9.9,1.78) -- (9.9,1.98);
  \node[ann, red!70!black, anchor=west] at (10.2,1.6) {setup $s$ of $F$ removed from $B_b$};
  \node[ann, below] at (5.1,2) {$F_b$: $-(\Delta-p(F_b))$};
  \node[ann, above] at (6.7,2.6) {$+\,p(F_b)$};
  \node[ann, above] at (11.1,2.6) {$-\,s$};
  \node[anchor=east, font=\small] at (-0.15,0.3) {$\pi_2$};
  \draw[oth] (0,0) rectangle (1.4,0.6) node[midway, lbl] {$\cdots$};
  \draw[oth] (1.4,0) rectangle (3.4,0.6) node[midway, lbl] {$B_a\setminus F$};
  \draw[oth] (3.4,0) rectangle (5.8,0.6) node[midway, lbl] {$B_{a+1}\cdots B_{b-1}$};
  \draw[oth] (5.8,0) rectangle (7.8,0.6) node[midway, lbl] {$B_b\setminus F$};
  \draw[fs=cD] (7.8,0) rectangle (8.3,0.6) node[midway, lbl, fill=white, inner sep=1pt] {$s$};
  \draw[fb]  (8.3,0) rectangle (9.1,0.6) node[midway, lbl] {$F_b$};
  \draw[fa]  (9.1,0) rectangle (9.9,0.6) node[midway, lbl] {$F_a$};
  \draw[oth] (9.9,0) rectangle (12.3,0.6) node[midway, lbl] {$B_{b+1}\cdots B_r$};
  \draw[bat] (1.4,0) rectangle (3.4,0.6);
  \draw[bat] (5.8,0) rectangle (9.9,0.6);
  \draw[ghost] (3.15,-0.55) rectangle (3.65,-0.25);
  \draw[red!70!black] (3.15,-0.55) -- (3.65,-0.25) (3.15,-0.25) -- (3.65,-0.55);
  \draw[red!70!black, -{Stealth}] (3.4,-0.22) -- (3.4,-0.02);
  \node[ann, red!70!black, anchor=east] at (3.1,-0.4) {setup $s$ of $F$ removed from $B_a$};
  \node[ann, above] at (4.6,0.6) {$-\,(s+p(F_a))$};
  \node[ann, below] at (9.5,0) {$F_a$: $+(\Delta-s)$};
  \node[ann, above] at (11.1,0.6) {$-\,s$};
\end{tikzpicture}
\caption{The two moves in the proof, both starting from $\pi$, when $B_a$ and $B_b$ do not become empty (schematic). Hatched blocks are the family setup $s$ of $F$. Labels give the change in the completion times of the corresponding jobs ($-$: advanced, $+$: delayed).}
\label{fig:grouping}
\end{figure}

        \paragraph{Moving $F_b$ into $B_a$:} Let $\pi_1$ be the schedule obtained from $\pi$ after this move. We need to distinguish two cases, depending on whether batch $B_b$ becomes empty after this modification:
        \begin{itemize}
            \item $B_b \backslash F_b \neq \varnothing$: for every job $J_i \in F_b$, $C_i$ is advanced by $\Delta - p(F_b)$. For every job $J_i \notin F_b$, the consequence of this move on $C_i$ is given by the following table:
            \begin{table}[ht]
                \centering
                \begin{tabular}{lll}
                     \toprule
                     Job is in batch $B_{r'}$ such that... & & \\
                     \midrule
                     $r' < a$ & no delay & \\
                     $r' \in [a,b-1]$ & delayed by & $p(F_b)$ \\
                     $r' \geq b$ & advanced by & $s$\\
                     \bottomrule
                \end{tabular}
            \end{table}
            
            Therefore, after this move, the objective value increases by:
            \begin{align*}
                0 \leq f(\pi_1) - f(\pi) & = p(F_b)x - s (y - |F_b|) - |F_b| (\Delta - p(F_b)) \\
                & = p(F_b)(x + |F_b|) - s(y - |F_b|) - |F_b| \Delta
            \end{align*}
            \item $B_b \backslash F_b = \varnothing$: take the inequality just above and replace $s$ by $s + s_0$.
        \end{itemize}

        Since $s_0 > 0$ and $y \geq |F_b|$, we have in both cases:
        \[p(F_b)(x + |F_b|) - s (y - |F_b|) - |F_b| \Delta \geq 0\]
        \begin{equation}
            p(F_b)(x + |F_b|) \geq |F_b| \Delta
            \label{eq:group1}
        \end{equation}

        \paragraph{Moving $F_a$ into $B_b$:} Let $\pi_2$ be the schedule obtained from $\pi$ after this move. We need to distinguish two cases, depending on whether batch $B_a$ becomes empty after this modification:
        \begin{itemize}
            \item $B_a \backslash F_a \neq \varnothing$: for every job $J_i \in F_a$, $C_i$ is delayed by $\Delta - s$. For every job $J_i \notin F_a$, the consequence of this move on $C_i$ is given by the following table:
            \begin{table}[ht]
                \centering
                \begin{tabular}{lll}
                     \toprule
                     Job is in batch $B_{r'}$ such that... & & \\
                     \midrule
                     $r' < a$ & no change & \\
                     $r' \in [a,b-1]$ & advanced by & $s + p(F_a)$ \\
                     $r' \geq b$ & advanced by & $s$\\
                     \bottomrule
                \end{tabular}
            \end{table}
            
            Therefore, after this move, the objective value is increased by:
            \begin{align*}
                0 \leq f(\pi_2) - f(\pi) & = -(p(F_a) + s)(x - |F_a|) - s y + |F_a| (\Delta - s) \\
                & = -(p(F_a) + s)(x - |F_a|) - s (y + |F_a|) + |F_a| \Delta
            \end{align*}
            \item $B_a \backslash F_a = \varnothing$: take the inequation just above and replace every $s$ by $s + s_0$.
        \end{itemize}
        Since $s_0 > 0$ and $x \geq |F_a|$, we have in both cases:
        \[-(p(F_a) + s)(x - |F_a|) - s (y + |F_a|) + |F_a| \Delta \geq 0\]
        \[|F_a| \Delta \geq (p(F_a) + s)(x - |F_a|) + s (y + |F_a|)\]
        \begin{equation}
            |F_a| \Delta \geq s(x + |F_b|)
            \label{eq:group2}
        \end{equation}

        By multiplying (\ref{eq:group1}) by $|F_a|$ and (\ref{eq:group2}) by $|F_b|$, one obtains:
        \[|F_a|p(F_b)(x + |F_b|) \geq |F_a| |F_b| \Delta \geq s |F_b| (x + |F_b|)\]
        Hence $|F_a|p(F_b) \geq s |F_b|$. $|F_a| \leq |F| - 1$, and $p(F_b) \leq p_{max}(F) |F_b|$. Therefore:
        \[s \leq (|F| - 1) p_{max}(F)\]
        we have thus proved the contrapositive of the lemma.
    \end{proof}

    \subsection{A mass-balancing lemma}
    
    We define the \emph{mass} of a family $F$ as $\mu_F := s + p(F)$, and for every $B_{(j,b)}$, its mass $\mu_{(j,b)}$ as the following quantity:
    \[\mu_{(j,b)} := \sum_{F \in \mathcal{F}_{(j,b)}} s + p(F \cap B_{(j,b)}) = s|\mathcal{F}_{(j,b)}| +  p(B_{(j,b)}) = \tau(B_{(j,b)}) - s_0\]
    Assuming Lemma \ref{lemma:group} is verified, every optimal schedule assigns jobs from one family into a unique batch. Thus we have $\mu_{(j,b)} = \sum_{F \in \mathcal{F}_{(j,b)}} \mu_F$. Now, we will work under the assumption that the mass of a family is proportional to the number of jobs: let $\lambda > 0$ such that for every family $F$, $\mu_F = \lambda|F|$.
    
    The aim of this subsection consists in proving that if this assumption is true, then the optimal sequencing of families into batches is the one that balances masses in a specific way. 

    Given a schedule $\pi$, note $\mu_1, \dots, \mu_r$ the masses of batches $B_1, \dots, B_r$.  Under the two earlier assumptions, for every batch $B_{r'}$, $\mu_{r'} = \lambda |B_{r'}|$. The objective value can be rewritten:
    \begin{align*}
        f(\pi) & = \displaystyle \sum_{r' = 1}^r |B_{r'}|C_{r'} = \displaystyle\sum_{r' = 1}^r \frac{\mu_{r'}}{\lambda}\left(r's_0 + \sum_{r'' \leq r'}\mu_{r''}\right) \\
        & = \frac{1}{\lambda} \left[s_0\sum_{r' = 1}^r r'\mu_{r'} + \frac{1}{2}\left(M^2 + \sum_{r' = 1}^r (\mu_{r'})^2\right)\right]
    \end{align*}
    where $M :=\sum_{r'} \mu_{r'} = ks + p(\{J_1, \dots, J_n\})$  is a constant that depends only on the number of families and the processing times. The following result is an optimality result on the mass profile $\mu$:
    \begin{lemma}
        For any given $\sigma \geq 0$ and for every sequence $(\mu_r)_{r \geq 1}$ with a finite number of terms and only terms $> 0$, let:
        \[\Phi_{\sigma}(\mu) := \sigma \sum_r r\mu_r + \frac{1}{2}\sum_r \mu_r^2\]
        For any $M > 0$, the unique minimizer $\mu^*$ of $\Phi_\sigma$ (among sequences with a finite number of terms and only terms $> 0$) such that $\sum_r \mu^*_r = M$ is a decreasing arithmetic sequence with common difference $\sigma$. Its length is the unique integer $b\geq 1$ such that $\sigma b(b-1) < 2M \leq \sigma b(b+1)$.
        \label{lemma:minimizer}
    \end{lemma}

\begin{proof}
        In order to prove this lemma, we will prove, in order, the following statements:
        \begin{itemize}
            \item[\textbf{a)}] There exists a unique integer $b^* \geq 1$ such that $\sigma b^* ( b^* - 1) < 2M < \sigma b^*(b^* +1) $.
            \item[\textbf{b)}] Let $Q := M/b^* + \sigma(b^*+1)/2$ and $\forall k \in [b^*], \mu^*_k := Q - \sigma k$. Then $\sum_k \mu^*_k = M$ and $Q \leq \sigma(b^*+1)$.
            \item[\textbf{c)}] For every sequence $\mu$ with a finite number of terms and only terms $> 0$ such that $\sum \mu = M$: $\Phi_\sigma(\mu) \geq \Phi_\sigma(\mu^*)$, and $\Phi_\sigma(\mu) = \Phi_\sigma(\mu^*)$ implies that $\mu = \mu^*$ (same length and same terms)
        \end{itemize}

        \paragraph{a)} Let $g : b \in \mathbf{N} \mapsto \sigma b(b+1)$. $g(0) = 0$, $g$ is strictly increasing and goes to infinity. Therefore there is a unique integer $b^* \geq 1$ such that $2M \in ]g(b^* - 1), g(b^*)]$.

        \paragraph{b)} $\sigma > 0$ so $\mu^*$ is decreasing. Its smallest term is $\mu^*_{b^*} = Q - \sigma b^* = M/b^* - \sigma(b^* - 1)/2$. Since $2M > \sigma b^* (b^* - 1)$ by \textbf{a)}, $\mu^*_{b^*} > 0$. So all terms of $\mu^*$ are positive. Then, $\sum_k \mu^*_k = b^* Q - \sigma b^* (b^* + 1)/2 = M$. Finally, $Q - \sigma(b^* + 1) = M/b^* - \sigma(b^*+1)/2 \leq 0$ by \textbf{a)}.

        \paragraph{c)} Let $\mu$ a sequence of sum $M$, with a finite number of terms and only terms $> 0$. If $\mu$ and $\mu^*$ have different lengths, assume one of them is completed by terms equal to $0$. Let $R$ be the common length of both sequences. Both $\mu$ and $\mu^*$ have sums equal to $M$, and:
        \[\Phi_\sigma(\mu) - \Phi_\sigma(\mu^*) = \sigma \sum_{k = 1}^R k(\mu_k - \mu^*_k) + \frac{1}{2} \sum_{k = 1}^R \mu_k^2 - (\mu_k ^*)^2 = \sum_{k = 1}^R (\sigma k + \mu^*_k)(\mu_k - \mu^*_k) + \frac{1}{2} \sum_{k = 1}^R (\mu_k -\mu_k ^*)^2\]
        For every $k \in [R]$, $(\sigma k + \mu^*_k)(\mu_k - \mu^*_k) \geq Q(\mu_k - \mu^*_k)$. Indeed, if $k \leq b^*$, then $\sigma k + \mu^*_k = \sigma k + Q - \sigma k = Q$. If $k > b^*$, then $\mu^*_k = 0$ and $\sigma k (\mu_k - \mu^*_k) =  \sigma k \mu_k \geq \sigma (b^* + 1) \mu_k \geq Q \mu_k$ by \textbf{b)}, and $Q \mu_k = Q (\mu_k - \mu^*_k)$.
        
        Then, $\sum_{k = 1}^R (\sigma k + \mu^*_k)(\mu_k - \mu^*_k) \geq Q \sum_{k = 1}^R (\mu_k - \mu^*_k) = Q(M - M) = 0$.
        
        Therefore, $\Phi_\sigma(\mu) - \Phi_\sigma(\mu^*) \geq \displaystyle \frac{1}{2} \sum_{k = 1}^R (\mu_k -\mu_k ^*)^2 \geq 0$, and $\Phi_\sigma(\mu) - \Phi_\sigma(\mu^*)  = 0$ iff $\forall k \in [R], \mu_k = \mu_k ^*$.
    \end{proof}

    \subsection{Time to construct the reduction}
    
    Now it is time to construct explicitly the reduction from \textsc{3-Partition}. Let there be $w = 3m$ elements of sizes $a_1, \dots, a_w$ and a bound $B \in \mathbf{N}$ such that $mB = \sum_k a_k$ and for all $k \in [w], B/4 < a_k < B/2$. We construct an instance of $1 \mid  \text{s-batch}, s \mid \sum C_i$ where all jobs have processing times 1 or 2. Let:
    \[\beta := mB + 1, \quad s := 3\beta, \quad s_0 := 16\beta \]
    \begin{itemize}
        \item For families $F_k, k \in [3m]$, "item" family $F_k$ contains $\beta + a_k$ jobs. $3a_k$ jobs are of processing time 2 and the rest with processing time 1;
        \item For families $H_k, k \in [2m(m-1)]$, "dummy" family $H_k$ contains $\beta$ jobs with processing time 1.
    \end{itemize}
    \begin{table}[ht]
        \centering
        \begin{tabular}{l|cccc}
        \toprule
            Family type & \ Nb families \ & $|F|$ & \ Total p. time $p(F)$ \  & \  Mass $\mu_F = s + p(F)$ \  \\
            \midrule
            "Item" families & $3m$ & $\beta + a_k$ & $\beta + 4a_k$ & $4\beta + 4a_k$\\
            "Dummy" families \ & $2m(m-1)$ & $\beta$ & $\beta$ & $4\beta$ \\
            \bottomrule
        \end{tabular}
        \label{tab:placeholder}
    \end{table}
    For every family $F_k$, $p_{max}(F_k)(|F_k|-1) = 2(\beta + a_k - 1) < s$ so Lemma \ref{lemma:group} is verified, and $\mu_{F_k} = s + p(F_k) = 4 |F_k|$. Also for every family $H_k$, $s + p(H_k) = 4 |H_k|$. The sum of the masses of all families is $M := 4\beta m(2m+1)+4mB$. The following lemma completes the proof:
    \begin{lemma} Let $\forall r \in [m], \mu^*_r := 4\beta(4(m-r)+3) + 4B$. The two following properties are verified:
    \begin{enumerate}
    \item[a.] $\sum_r \mu^*_r = M$ and $\mu^*$ is the minimizer given in Lemma \ref{lemma:minimizer};
    \item[b.] For any schedule for the instance we just constructed such that every family is grouped into an unique batch, the mass of every batch $B_r$ is equal to $\mu^*_r$ iff every batch $B_r$ collects exactly $4(m-r)$ "dummy" families and 3 "item" families that correspond to jobs such that $\sum a_k = B$.
    \end{enumerate}
    \label{lemma:reduction}
    \end{lemma}

    \begin{proof}
    \begin{enumerate}
        \item[a.] $\sum_r \mu^*_r = 4\beta(3m + 4m(m-1)/2) + 4Bm = 4\beta m(2m+1) + 4mB = M$. It is a decreasing sequence of common difference $16 \beta = s_0$. Also, $\displaystyle \frac{2M}{s_0 m} = \frac{8\beta (2m+1) + 8B}{16 \beta} = m + \frac{1}{2} + \frac{\beta - 1}{2m\beta} \in ]m-1,m+1]$. So $s_0m(m-1) < 2M \leq s_0m(m+1)$

        \item[b.] Consider a schedule where every family is scheduled in a unique batch. Therefore, for every batch $B_r$, there is a set $\mathcal{F}_r$ of "item" families and a set $\mathcal{H}_r$ of "dummy" families such that the mass of $B_r$ is equal to:
        \[\sum_{F_k \in \mathcal{F}_r} (4\beta + 4a_k) + \sum_{H_k \in \mathcal{H}_r} 4\beta\]
        and $\sum_{F_k \in \mathcal{F}_r}4a_k \in [0,4\beta[$, so in the Euclidian division of the mass of $B_r$ by $4\beta$ the quotient is $|\mathcal{F}_r|+|\mathcal{H}_r|$ and the remainder is $\sum_{F_k \in \mathcal{F}_r}4a_k$.
        
        In the Euclidian division of $\mu^*_r$ by $4 \beta$, the quotient is $4(m-r)+3$ and the remainder is $4B$. So the mass of every batch $B_r$ is $\mu^*_r$ iff for every $r \in [m]$, $\sum_{F_k \in \mathcal{F}_r}a_k = B$ and $|\mathcal{F}_r|+|\mathcal{H}_r| = 4(m-r)+3$. Since by assumption $\forall k, B/4 < a_k < B/2$, $\sum_{F_k \in \mathcal{F}_r}a_k = B$ iff $|\mathcal{F}_r| = 3$. The mass of every batch $B_r$ is $\mu^*_r$ iff for every $r \in [m]$, $|\mathcal{F}_r| = 3$, $\sum_{F_k \in \mathcal{F}_r}a_k = B$, and $|\mathcal{H}_r| = 4(m-r)$.
    \end{enumerate}
        
    \end{proof}

Let $\theta := \displaystyle \frac{1}{4}\left[\frac{M^2}{2} + \Phi_{s_0}(\mu^*)\right]$. If the instance $(a_1, \dots, a_w)$ for \textsc{3-Partition} is positive, then in the instance constructed above, consider a schedule $\pi$ with $m$ batches, such that every batch $B_r, r \in [m]$ groups $4(m-r)$ "dummy" families and the 3 "item" families corresponding to a bin in a solution to the \textsc{3-Partition} instance. According to Lemma \ref{lemma:reduction}a, for every batch $B_r$, its mass is $\mu^*_r$. Therefore, $f(\pi) = \theta$. So the instance for $1 \mid \text{s-batch},s \mid \sum C_i$ is positive.

If the instance for $1 \mid \text{s-batch},s \mid \sum C_i$ is positive, then there exists an optimal schedule $\pi^*$ such that $f(\pi^*) \leq \theta$. By Lemmas \ref{lemma:group} and \ref{lemma:reduction}a, $\pi^*$ never splits a family into several batches, and the mass of every batch $B_r$ is $\mu^*_r$. Then Lemma \ref{lemma:reduction}b asserts that one can map every of the $m$ batches to a triplet of jobs such that $\sum_k a_k = B$, so the instance $(a_1, \dots, a_w)$ for \textsc{3-Partition} is positive.

\newpage
\section{The case with multiple machines}

\subsection{A convexity argument}

By showing that a certain lower bound on the objective function is strictly convex, and then showing that this lower bound is attained if and only if the optimal solution has a specific structure, we will replace both lemmas from the previous proof. First, let us define this lower bound.

\begin{definition}
    For a given $\sigma > 0$ and a given $\lambda > 0$, for every $M > 0$, define:
    \[\Psi_\sigma(M) := \inf\{\Phi_\sigma(\mu) : \mu \text{ finite, positive sequence s.t.} \sum_r \mu_r = M\} \]
    \[L_{\lambda,\sigma}(M) := \frac{1}{\lambda}\left(\Psi_\sigma(M) + \frac{M^2}{2}\right)\]
    We let $\Psi_\sigma(0) = 0$ and $L_{\lambda,\sigma}(0) = 0$.
    
\end{definition}

\begin{lemma}
    \begin{enumerate}
        \item For a given $\sigma > 0$, for every $M > 0$, the infimum of $\Phi_\sigma$ is attained by a unique sequence $\mu^*(M)$, which is the decreasing arithmetic sequence of common difference $\sigma$ such that the last term verifies $0 < \mu^*_R \leq \sigma$.
        \item For a given $\sigma > 0$ and a given $\lambda > 0$, $\Psi_\sigma$ is convex on $[0,\infty)$ and $L_{\lambda,\sigma}$ is strictly convex on $[0,\infty)$.
    \end{enumerate}
    \label{lemma:convex}
\end{lemma}
\begin{proof}
    \begin{enumerate}
        \item This is simply Lemma \ref{lemma:minimizer}.
        \item Let $M_1,M_2 \geq 0$ and $t \in [0,1]$. Consider $\mu_1$ and $\mu_2$ of respective sums $M_1$ and $M_2$, except that one of the them is completed with zeroes such that both sequences have the same length. Then the sum of sequence $t\mu_1 + (1-t)\mu_2$ is $tM_1 + (1-t)M_2$. $\Phi_\sigma$ is a convex function (a linear part plus a sum of squares), therefore $\Phi_\sigma(t\mu_1 + (1-t)\mu_2) \leq t\Phi_\sigma(\mu_1) + (1-t)\Phi_\sigma(\mu_2)$. Hence $\Psi_\sigma(tM_1 + (1-t)M_2) \leq t\Phi_\sigma(\mu^*(M_1)) + (1-t)\Phi_\sigma(\mu^*(M_2)) = t\Psi_\sigma(M_1) + (1-t)\Psi_\sigma(M_2)$. The convexity of $L_{\lambda,\sigma}$ follows.
    \end{enumerate}
\end{proof}

Next, we define a set of conditions under which the lower bound we just introduced is attained if and only if the schedule has the mass-balancing structure we seek.

\begin{definition}
    Given $\lambda > 0$, an instance of our problem is called \emph{$\lambda$-regular} if for every family $F$:
    \[s + p(F) = \lambda|F|\]
    and for every strict subset $P \subsetneq F$:
    \[s + p(P) > \lambda |P|\]
    In any schedule on a $\lambda$-regular instance, for any given batch $B$, we name \emph{excess} the discrepancy between its mass $\mu(B)$ and $\lambda$ times the number of jobs processed in the batch. Let $\mathcal{F}(B)$ be the set of families with at least one job processed in the batch. The excess $e(B)$ is equal to:
    \[e(B) := \mu(B) - \lambda|B| = \sum_{F \in \mathcal{F}(B)} (s + p(F \cap B) - \lambda |F \cap B|)\]
    \label{def:lambda}
\end{definition}

\begin{lemma}
    Given a $\lambda$-regular instance with $m$ machines, $\sigma := s_0$, and some schedule $\pi$, the following properties are verified:
    \begin{enumerate}
        \item For every batch $B_{(j,b)}$, $e(B_{(j,b)}) = 0$ iff $B_{(j,b)}$ is a union of whole families.
        \item For every machine $j \in [m]$, let $n_j := \sum_{r = 1}^{b_j} |B_{(j,b)}|$ be the number of jobs processed by that machine, and let $f_j(\pi)$ be the average completion time for jobs processed by that machine.
        \[f_j(\pi) \geq L_{(\lambda,\sigma)}(\lambda n_j)\]
        with equality iff the two following conditions are verified:
        \begin{itemize}
            \item[(a)] every batch on this machine is a union of whole families
            \item[(b)] the mass sequence $(\mu(B_{(j,1)}), \dots, \mu(B_{(j,b_j)}))$ is exactly $\mu^*(\lambda n_j)$
        \end{itemize}
        \item 
        \[
            f(\pi) \geq mL_{\lambda,\sigma}\left(\frac{\lambda n}{m} \right)\]
        with equality iff conditions (a) and (b) are verified, and for every machine $j \in [m]$, $n_j = n/m$.
    \end{enumerate}
\end{lemma}

\begin{proof}
    \begin{enumerate}
        \item This follows directly from Definition \ref{def:lambda}.
        \item \begin{align*}
            f_j(\pi) & = \sum_{r = 1}^{b_j} |B_{(j,r)}|\sum_{r' = 1}^r \sigma + \mu(B_{(j,r')}) \\
            & = \sum_{r = 1}^{b_j} r \sigma |B_{(j,r)}| + \sum_{r = 1}^{b_j} |B_{(j,r)}| \sum_{r' = 1}^r  \lambda|B_{(j,r')}|+  \underbrace{\sum_{r = 1}^{b_j} |B_{(j,r)}| \sum_{r' = 1}^r  e(B_{(j,r')})}_{\geq 0\text{, equal iff (a)} } \\
            & \geq \frac{1}{\lambda} \left(\sum_{r = 1}^{b_j} r \sigma \lambda|B_{(j,r)}| + \sum_{r = 1}^{b_j} \lambda|B_{(j,r)}| \sum_{r' = 1}^r  \lambda|B_{(j,r')}|\right)
        \end{align*}
        Let $\mu'_r := \lambda|B_{(j,r)}|$ for every $r \in [b_j]$. We obtain:
    \begin{align*}
        f_j(\pi) &\geq \frac{1}{\lambda} \left(\sum_{r = 1}^{b_j} r \sigma \mu'_r + \sum_{r = 1}^{b_j} \mu'_r \sum_{r' = 1}^r  \mu'_{r'}\right) \\
        &\geq \frac{1}{\lambda}\left(\frac{(\lambda n_j)^2}{2} + \Phi_\sigma(\mu')\right) \\
        &\geq L(\lambda n_j)
    \end{align*}
    With equality iff (a). When (a) happens, $\mu'_r = \mu(B_{(j,r)})$, so (b).
    \item This result follows from the manipulations below:\begin{align*}
        f(\pi) & = \sum_{j = 1}^m f_j(\pi) \\
        & \geq \sum_{j = 1}^m L_{(\lambda,\sigma)}(\lambda n_j) & \text{equal iff (a) and (b)} \\
        & \geq m L_{(\lambda,\sigma)}\left(\frac{1}{m} \sum_{j = 1}^m \lambda n_j \right) & \text{by Jensen's inequality} \\
        & \geq m L_{(\lambda,\sigma)}\left(\frac{\lambda n}{m}\right)
    \end{align*}
    And Jensen's inequality becomes an equality iff all $n_j$ are equal to $n/m$, because $L_{\lambda, \sigma}$ is \emph{strictly} convex.
    \end{enumerate}
    \label{lemma:result}
\end{proof}

\subsection{Reduction}
Let there be $w = 3q$ elements of sizes $a_1, \dots, a_w$ and a bound $B \in \mathbf{N}$ such that $qB = \sum_k a_k$ and for all $k \in [w], B/4 < a_k < B/2$. Assume that there exist $m, m' \geq 1$ such that $q = mm'$. We will come back to this later in the final subsection. We construct an instance of $Pm \mid  \text{s-batch}, s \mid \sum C_i$ where all jobs have processing times 1 or 2. Let:
    \[\beta := qB + 1, \quad s := 3\beta, \quad s_0 := 16\beta \]
    \begin{itemize}
        \item For families $F_k, k \in [3q]$, "item" family $F_k$ contains $\beta + a_k$ jobs. $3a_k$ jobs are of processing time 2 and the rest with processing time 1;
        \item For families $H_k, k \in [2q(m'-1)]$, "dummy" family $H_k$ contains $\beta$ jobs with processing time 1.
    \end{itemize}
    \begin{table}[ht]
        \centering
        \begin{tabular}{l|cccc}
        \toprule
            Family type & \ Nb families \ & $|F|$ & \ Total p. time $p(F)$ \  & \  "Mass" $s + p(F)$ \  \\
            \midrule
            "Item" families & $3q$ & $\beta + a_k$ & $\beta + 4a_k$ & $4\beta + 4a_k$\\
            "Dummy" families \ & $2q(m'-1)$ & $\beta$ & $\beta$ & $4\beta$ \\
            \bottomrule
        \end{tabular}
        \label{tab:placeholder}
    \end{table}
    The total number of jobs is $n = \sum_k (\beta + a_k) + 2q(m'-1)\beta = 3q\beta + qB + 2q(m'-1)\beta$.
    \begin{lemma} Let:
    \[\bar M := \frac{4 n}{m} = 4(3m'\beta + m'B + 2m'(m'-1)\beta) = 4\beta m'(2m'+1) + 4m'B\]
    \[\theta := mL_{4,s_0}(\bar M)\]The three following assertions are true:
    \begin{enumerate}
        \item This instance is $4$-regular.
        \item $\mu^*(\bar M)$ is the sequence such that $\forall r, \mu^*_r(\bar M) = 4 \beta(4(m'-r) + 3) + 4B$.
        \item The instance $(a_1, \dots, a_{3q})$ is positive for \textsc{3-Partition} iff there exists a schedule $\pi$ for the instance we constructed such that $f(\pi) \leq \theta$.
    \end{enumerate}
    \end{lemma}

    \begin{proof}
        \begin{enumerate}
            \item Let $P$ be a non-empty subset of a family $F$. Let $d = |F| - |P|$. If $F$ is a "dummy" family then $s + p(P) - 4|P| = 3 \beta - 3|P| = 3d$. If $F$ is an "item" family $F_k$, $P$ contains at least $3a_k - d$ items of processing time 2 so $p(P) \geq |P| + 3a_k - d$. Therefore $s + p(P) - 4|P| \geq 3 \beta + 3a_k - d - 3|P| = 3 \beta + 3a_k - d - 3|F| + 3d = 2d$. In both cases, the excess is 0 iff $|P| = |F|$.

            \item Simply use assertion 1 in Lemma \ref{lemma:convex}, or the proof in Lemma \ref{lemma:minimizer}.

            \item ($\implies$) For every machine $j \in [m]$, for every $r \in [m']$, fill batch $B_{(j,r)}$ with $4(m'-r)$ dummy families and one of the triplets from a packing that satisfies \textsc{3-Partition}. The number of jobs in every machine is constant, and conditions (a) and (b) from assertion 2 in Lemma \ref{lemma:result} are verified. Therefore, the result follows from assertion 3 in Lemma \ref{lemma:result}.

            ($\impliedby$) If there is a schedule $\pi$ such that  $f(\pi) \leq \theta$, assertion 3 in Lemma \ref{lemma:result} ensures it is an equality, that the number of jobs in every machine is constant, and that conditions (a) and (b) from assertion 2 in Lemma \ref{lemma:result} are verified. With the same reasoning as in the proof of Lemma \ref{lemma:reduction}b, one can map every of the $q = mm'$ batches to a triplet of jobs such that $\sum_k a_k = B$, therefore the instance $(a_1, \dots, a_{3q})$ for \textsc{3-Partition} is positive.
        \end{enumerate}
    \end{proof}

    \subsection{Fixed vs arbitrary number $m$ of machines}
    
    If one assumes $m' = 1$ in the previous subsection, then this is a reduction from \textsc{3-Partition} to $P \mid \text{s-batch},s \mid \sum C_i$, the case with an arbitrary number of machines.

    For a reduction to the case with a fixed number $m \geq 2$ of machines, one needs to assume that $q$ is divisible by $m$, and then let $m' := q/m$. Fortunately, \textsc{3-Partition} stays $NP$-hard when the number of triplets is required to be divisible by a fixed $m$. Therefore for any fixed $m$, $Pm \mid \text{s-batch},s \mid \sum C_i$ is strongly $NP$-hard.

    The proof in the previous subsection also applies to the case with $m = 1$, and can replace the $NP$-hardness proof given for the single-machine case.

\end{document}